# Vibrational Probe-Enabled Metabolic Imaging with MIP

Sydney O. Shuster and **Caitlin M. Davis**

**Abstract.** Mid infrared photothermal (MIP) imaging is an exciting new tool for investigating metabolism as it is well resolved in time and space and is compatible with small, non-disruptive vibrational probes which can be used to follow metabolic pathways. Researchers have successfully employed MIP imaging with both isotopic and bioorthogonal labels to follow lipogenesis and protein synthesis. Isotope labels rely on mass differences to shift vibrational modes of newly synthesized biomolecules. Bioorthogonal probes with triple-bond character make use of the cell silent region to track metabolic pathways with high specificity. These vibrational probes have already been used to answer complex biological questions. For example, MIP and isotope labeling has revealed antibiotic resistance in single bacteria and demonstrated how palmitic acid causes buildup of toxic lipogenesis intermediates. Bioorthogonal labels were applied to track enzyme activity across organisms, revealing interactions between caspases and phosphatases during apoptosis. Moving forward, similar strategies can be used to follow nucleic acid and carbohydrate metabolism. Future directions also include multiplexing of MIP with other techniques, following single labeled proteins though metabolism, and tracking drug breakdown.

Sydney O. Shuster
Department of Chemistry, Yale University, New Haven, Connecticut 06511, United States.
sydney.shuster@yale.edu

Caitlin M. Davis
Department of Chemistry, Yale University, New Haven, Connecticut 06511, United States.
c.davis@yale.edu

# 1. Introduction.

Metabolism of biomolecules is central to all life processes, and understanding the cell’s regulation of chemical reactions has fascinated biochemists for decades. In recent years, however, the focus of metabolic research has shifted from identifying which reactions occur and which enzymes guide them to resolving the spatial organization and command that the cell or organism exerts over metabolism (1–3). Metabolism is dynamic in space and time, rapidly reacting to stressors by fine tuning chemical reactions occurring in membrane-bound organelles, transient phase-separated condensates, fibrils and aggregates, and more (1). Not only is metabolism heterogenous across an individual cell, but it can also be highly heterogeneous between cells, for both eukaryotic and prokaryotic cell populations (4,5). Therefore, methods that broadly track metabolism at the subcellular and single-cell level are highly desirable.

Imaging of metabolism *in situ* has largely been limited to fluorescence microscopy due to the complexity of tracking biomolecules with high specificity and sensitivity within the cellular milieu. Metabolism of all four classic biomolecule types (proteins, lipids, carbohydrates, and nucleic acids, Fig. 1) has been studied using fluorescent labels and fluorescence microscopy (6). Fluorescently labeled molecules can be detected at single molecule levels and tracked in real time with a spatial resolution of ~250 nm on traditional epifluorescence microscopes or even higher with super-resolution fluorescence techniques (7–9). However, fluorescence is not without its flaws. The genetically-encodable green fluorescent protein (GFP) and its derivatives are widely used to label proteins in live cells, but their large size can disrupt the protein of interest and its binding partners (10–12). Dyes are much smaller and brighter but most must be incorporated *ex situ* and tend to be highly charged, which can cause mislocalization (13,14). Immunofluorescence can label almost any biomolecule of interest, but is generally restricted to fixed cells and therefore single snapshots in time (15). Further, some biomolecules cannot be fluorescently labeled, and others, when fluorescently labeled, no longer behave like their unlabeled counterparts. For example, fluorescently labeled glucose is a useful tool for measuring cellular glucose uptake, but it cannot be used to track glycolysis because it is not metabolized (16,17). A small, non-disruptive, easy-to-use label would be ideal for tracking live-cell metabolic processes.

Probes that preserve the chemical structure of a molecule are an appealing option for tracking cellular metabolism because they have the same biochemical properties as their unlabeled equivalents. Radioactive labels predate fluorescent labels for tracking metabolic processes by detecting radioactive decay (18). For example, glycolytic rates have been measured using $^{14}C$-glucose, $^{3}H$-glucose, and $^{18}F$-fluorodeoxyglucose (19). However, radioactive samples can be expensive and dangerous to work with, ionizing radiation is damaging to the cell, and spatial information is limited to the millimeter scale (20). In the same spirit, stable isotope labels have been well characterized by mass spectrometry, NMR spectroscopy, and vibrational (Raman and infrared (IR)) spectroscopy and provide minimally disruptive metabolic imaging labels (21,22). Additionally, bioorthogonal moieties with triple bond character are a small structural perturbation, rarely found in nature, that can be tracked specifically by vibrational imaging (23–26). However, despite IR microscopy providing complementary chemical details to Raman microscopy, its application is hampered in live systems by low spatial resolution as well as strong water absorption in the mid-IR. Mid-IR photothermal imaging (MIP), also known as optical photothermal IR microscopy (OPTIR) or IR photothermal microscopy (IPM), provides an attractive improvement to IR imaging, combining high chemical specificity from IR spectroscopy with the high spatial resolution from fluorescence microscopy. Numerous researchers have used vibrational probes with MIP to track metabolic processes in live and fixed cells. This work has spanned protein, lipid, and carbohydrate metabolism and helped answer questions in topics as broad-reaching as antibiotic resistance in bacteria and fatty acid scavenging in adipocytes.

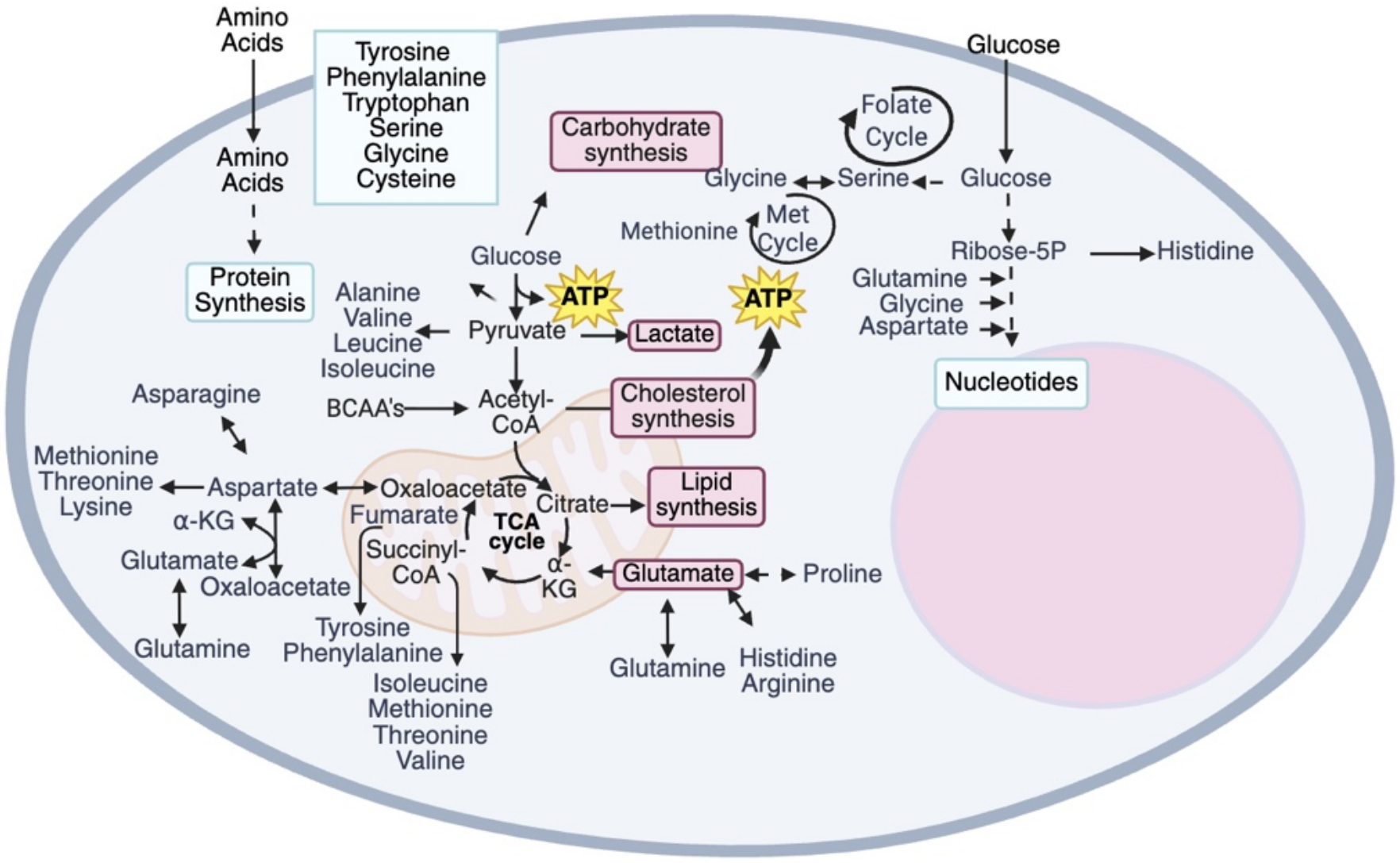

**Fig. 1.** A subset of major metabolic pathways in the cell. Organelles not to scale. Created in BioRender (27).

## 2. Vibrational Probes.

Ideal vibrational probes for *in situ* imaging exhibit IR absorption or Raman scattering in spectral regions that do not significantly overlap with those of biomolecules, allowing for easy identification of the tags in the cellular milieu. Many effective tags exist, reviewed elsewhere (23,28,29). The primary categories of vibrational tags for IR imaging are *2.1. Stable isotope labels* and *2.2. Bioorthogonal moieties*, though *2.3. Other vibrational probes* exist. Additionally, it is important to note that there are differences between other types of vibrational imaging and *2.4. MIP with vibrational labels*.

### 2.1. Stable isotope labels.

The use of stable isotopes as metabolic tracers exploits a fundamental property of molecular vibrations: the frequency of a chemical bond's oscillation depends on the masses of the atoms involved according to Hooke’s law (eq. 1):

$$\nu = \frac{1}{2\pi c}\sqrt{\frac{k}{\mu}} \tag{1}$$

where $\nu$ is frequency, $c$ is the speed of light, $k$ is the spring constant of the bond, and $\mu$ is the reduced mass of the bonded atoms (30). When a light atom in a molecule is replaced with a heavier isotope, the vibrational frequency decreases predictably, producing a red shift in the IR spectrum. The two most commonly employed stable isotopes for metabolic labeling, $^{13}C$ and $^{2}H$, each offer distinct advantages depending on the metabolic pathway of interest and the chemical bonds being probed.

$^{13}C$ labeling is perhaps the most versatile approach, as carbon is present in all organic molecules and participates in the vast majority of metabolic transformations. Incorporation of $^{13}C$ into metabolites produces shifts in C-H, C-C, and C=O stretching vibrations, typically on the order of 30–60 $cm^{-1}$ depending on the bond type and molecular context (29). For example, the intense carbonyl ester stretching band of lipids near 1740 $cm^{-1}$ shifts to approximately 1700 $cm^{-1}$ upon $^{13}C$ labeling of the fatty acid chains, which can be used to track *de novo* lipogenesis (DNL) (29). Uniformly labeled $^{13}C$ glucose ([U-$^{13}C$]glucose) has been used to trace carbon flux through glycolysis, the TCA cycle, and biosynthetic pathways (Fig. 1), with the incorporated label appearing over time in proteins and lipids (29,31). The way that $^{13}C$ glucose is metabolized depends on the environmental conditions and organisms. In bacteria, glucose primarily drives protein synthesis, while in mammalian adipocytes, glucose is largely metabolized into triglycerides (29). The ratio of $^{13}C$-shifted bands to $^{12}C$ bands provides a direct measure of the fractional incorporation of the labeled substrate.

$^{2}H$ substitution produces even larger spectroscopic shifts due to the doubling of atomic mass. C-H stretching vibrations near 2900–3000 $cm^{-1}$ shift to the C-$^{2}H$ region at approximately 2100–2200 $cm^{-1}$, moving entirely out of the crowded aliphatic C-H region into “the cell-silent region”, a spectral window with minimal interference from endogenous molecules (23). Though C-$^{2}H$ bonds have a molar absorptivity an order of magnitude lower than $^{13}C$=O, the lack of cellular background makes deuterium labeling particularly attractive for MIP applications (23). Deuterated water ($^{2}H_2O$) can be used to label newly synthesized biomolecules via incorporation during enzymatic reactions including the TCA cycle, providing a global measure of macromolecular synthesis (32). Alternatively, deuterated metabolic precursors, such as deuterated glucose or amino acids, can be used to trace specific metabolic pathways (33).

$^{15}N$ and $^{18}O$ labeling have been less commonly employed in vibrational spectroscopy of metabolism than $^{13}C$ and $^{2}H$, in part because nitrogen-containing bonds (such as amides and amines) exhibit smaller isotopic shifts and nitrogen is less abundant in many metabolite classes. $^{15}N$ labeling done via $^{15}N$ ammonium can be incorporated into proteins and nucleic acids via glutamate/glutamine (Fig. 1) (34,35). $^{18}O$ incorporation is used primarily as a probe with $^{13}C$ to increase the red-shift of the amide-I band (36,37). Labeling done with $H_2{}^{18}O$ incorporates the $^{18}O$ into both proteins and lipids through the TCA cycle (Fig. 1). The amide-I band (primarily C=O stretching with some C-N character) near 1650 $cm^{-1}$ does not shift significantly upon $^{15}N$ incorporation, while the amide-II band (N-H bending and C-N stretching) near 1550 $cm^{-1}$ shows a larger shift of ~15 $cm^{-1}$ (38).

## 2.2. Bioorthogonal moieties.

While stable isotopes offer minimal chemical perturbation, their modest spectroscopic shifts and the crowded nature of most IR spectral regions can limit detection. An alternative strategy takes advantage of small bioorthogonal functional groups containing triple bond character, specifically azide ($N_3$), nitrile (C≡N), and terminal alkyne (C≡C-H) moieties, that produce intense, narrow absorption bands in the "cell silent region" between 1900 and 2300 $cm^{-1}$. This spectral window lacks endogenous cellular absorption, providing contrast for detecting labeled molecules even at low concentrations (21,23,24).

Azide groups absorb strongly near 2100 $cm^{-1}$, with extinction coefficients typically ranging from 300–2000 $M^{-1}cm^{-1}$, making them among the most IR-intense biological labels available (23). Azide-modified metabolites, including azido sugars, azido amino acids, and azido lipids, have been developed to probe glycosylation, protein synthesis, and lipid metabolism, respectively (39–41). Azido amino acids can be incorporated both globally to probe protein synthesis and site-specifically using genetic code expansion to probe protein localization and folding (39,42). The chemical stability and small size of the azide group enable efficient incorporation with minimal disruption to metabolic pathways.

Nitrile groups (C≡N) absorb in a similar spectral region, typically between 2200–2250 $cm^{-1}$, with slightly lower extinction coefficients than azide groups but comparable bandwidth. Nitrile-containing amino acids, such as *p*-cyanophenylalanine, can be incorporated into proteins through genetic code expansion, enabling site-specific labeling (23). Nitrile-functionalized lipids and carbohydrates have also been synthesized for membrane and glycan imaging applications (43,44).

Terminal alkynes (R-C≡C-H) absorb near 2100–2150 $cm^{-1}$ in the IR. The C≡C stretching vibration is generally weaker than the azide or nitrile absorption in the IR, as it is a forbidden transition, making alkynes largely unusable for IR-based detection. However, alkynes have been extensively used in Raman microscopy, particularly stimulated Raman scattering (SRS) imaging, where the C≡C stretch produces a strong Raman band near 2100 $cm^{-1}$ (21). Alkyne-modified metabolites, amino acids, fatty acids, and mitochondrial probes have enabled Raman imaging of protein synthesis, lipid metabolism, and mitochondrial activity (24).

## 2.3. Other vibrational probes.

A variety of other vibrational probes have been used in IR spectroscopy, but not often for tracking metabolism. These include cysteine thiols (~2600 $cm^{-1}$), metal carbonyls (1900-2100 $cm^{-1}$) and fluorocarbons (~1200 $cm^{-1}$) (23). Fluorocarbons overlap heavily with the biological fingerprint region and, thus, are likely of limited use for metabolic tracking. The S-H vibration of cysteine is weak and strongly modulated by the environment, complicating metabolic applications. More promising are metal carbonyls; they largely absorb in the cell-silent region, have molar absorptivities in the range of 4000 $M^{-1}cm^{-1}$, and are sensitive to protein folding and environment (23,45,46). Indeed, metal carbonyls have been used with FTIR (47), synchrotron IR (46), and atomic force microscopy photothermal IR (46) to follow labeled drugs and proteins across the cell. However, given that these probes are rarely used in a metabolic context (i.e. observing the breakdown or transformation of the labeled biomolecule) and metal carbonyls have not yet been used with MIP, we will not cover this label in depth. For a relevant review see Lam et al. (48).

## 2.4. MIP with vibrational labels.

FTIR and quantum cascade laser-IR microscopy have utilized stable vibrational labeling for metabolic imaging, though they are substantially limited by the diffraction limit of mid-IR light (typically 3–10 μm spatial resolution) and by strong water absorption, which complicates measurements in living cells (49). For example, FTIR microscopy can distinguish cell types by differences in the spectra coming from different ratios of biomolecules and metabolites, but rarely at the single-cell level given its spatial resolution (50,51). Despite these limitations, FTIR microscopy has been used to map $^{13}C$ and azide-labeled lipid and protein synthesis (29) and deuterium incorporation during cell growth (32).

Spontaneous Raman microscopy and coherent Raman techniques are complementary techniques to IR that offer superior spatial resolution to diffraction limited IR microscopy and enable collection in aqueous environments. Spontaneous Raman, however, is typically hindered by low cross-sections ($10^{10}$ lower than IR), limiting imaging speed, and coherent Raman techniques require complex collection or limited spectral coverage (23,29,52,53). Despite these limitations, these approaches, especially SRS, coupled with stable isotope or alkyne labels have enabled visualization of lipid synthesis (54–56), protein turnover (57), and DNA (58) in living cells and tissues at submicron resolution (59). This established proof of principle that small perturbations can reveal metabolic dynamics in complex biological systems.

Although many IR and Raman probes can be straightforwardly used with MIP, it should not be assumed that any vibrational probe will be a useful MIP probe. The high spatial resolution of MIP requires high concentrations (from low micromolar to low millimolar depending on vibration of interest, but generally 200 μM or greater for proteins) within the spatially resolved voxels (60–62). Additionally, the visible laser used for detection in MIP can destroy photo-sensitive IR probes. For example, *p*-azidophenylalanine, a photoactivatable click and IR probe, was deactivated and undetectable using MIP (63). Nonetheless, the high spatial resolution, complementary information to Raman, and compatibility with live-cell imaging make MIP a promising tool for metabolic imaging using IR probes.

When planning to use vibrational probes of metabolism with MIP, researchers should carefully consider the frequency range and extinction coefficient of the probe; the local concentration and rates of incorporation of the metabolic system; the size and preferred metabolic pathways of the host organelle, cell, or organism; and the capabilities of the instrument. Most metabolic precursors, including glucose, water, and fatty acids, are used by the cell for multiple purposes (Fig. 1). In addition, the way that metabolic precursors are processed can rapidly change in response to environmental cues and even differs between cell types in the same organism. Understanding where and to what degree probe incorporation will occur and the sensitivity of your instrument is critical for accurate tracking of metabolism. Further, relevant timescales in metabolism vary from subsecond to days or longer and the imaging speed of the MIP instrument must be adequate for the metabolic pathway of interest. Finally, although vibrational probes are small and generally nondisruptive, impacts from labeling, like the kinetic isotope effect, must be assessed and considered (64). In the next section, we will survey how MIP has been applied for metabolic imaging.

## 3. Metabolic Applications of Vibrational Probes and MIP.

MIP has been coupled with a variety of probes to track metabolism across many systems. In fact, the chemical signatures of each biomolecule type alone (carbohydrate, nucleic acid, protein, and lipid) can be used for *3.1. Label-free tracking of metabolism*. Both stable isotope labels and bioorthogonal moieties have been used to more specifically track *3.2. Lipid metabolism* and *3.3. Protein metabolism*. There are fewer studies of *3.4. Carbohydrate metabolism* and *3.5. Nucleic acid metabolism*, but the same approaches should translate to these systems and are a compelling future direction.

### 3.1. Label-free tracking of metabolism.

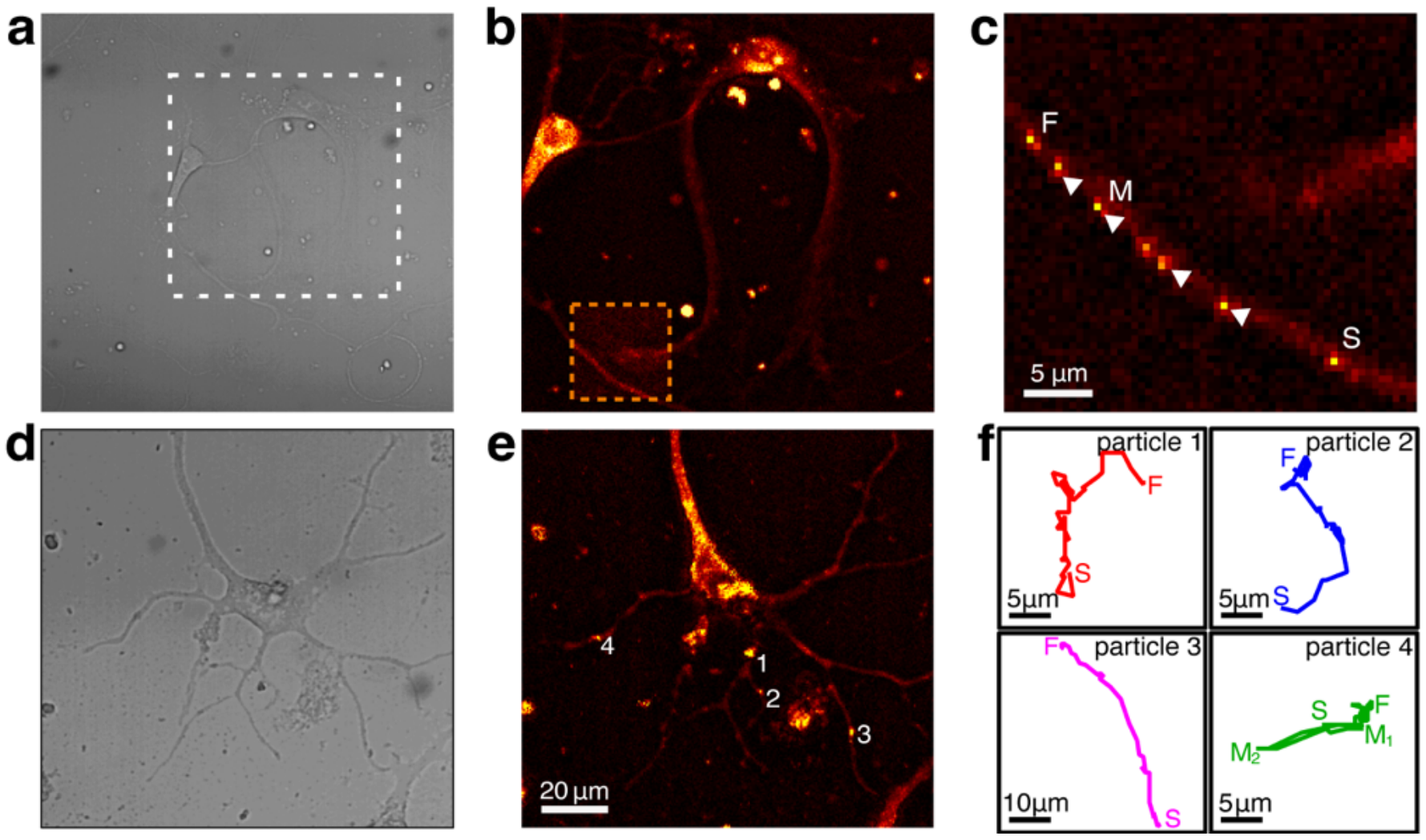

**Fig. 2.** Live-cell MIP microscopy images of neurons. (a) Bright-field and (b) MIP images at 1650 $cm^{-1}$ for a neuron after 2 days of growth. MIP measurements are conducted for the white box (125 µm × 125 µm) region in the bright-field image. (c) Superposed image of consecutive photothermal contrast images at the region of the orange box in panel b. The time steps are 20 s from position S to M (80 s total) and 60 s from position M to F (120 s total). (d) Bright-field and (e) MIP images at 1650 $cm^{-1}$ for a neuron after 7 days of growth. (f) Traces of each photothermal contrast (particles 1–4) in panel e. All contrast spots move through the dendrite structures from position S to M1, M2, and F. The scale bar is 10 µm. The total measurement time is 4 h with a frame-to-frame time interval of 340 s. Reprinted with permission from reference (67). Copyright © 2019 American Chemical Society.

One of the strengths of vibrational microspectroscopy is that, because biomolecules have unique chemical signatures, labels are not always necessary to track processes of interest. Significant metabolic work has been performed by MIP using no labels at all (61), but still identifying specific populations of biomolecules and following their dynamics (65,66). Depending on the type of MIP employed, metabolic processes can be followed on second to days or longer timescales.

One application showcasing the dynamic capabilities of MIP to follow biomolecule lifespan is seen in Lim et al. (67). The researchers follow oligodendrocytes and neurons, two types of brain cells, throughout their entire lifespans of several days. They captured protein dynamics in the oligodendrocyte as it divided and monitored protein transport along axons and dendrites in the neuron over minutes to hours (Figure 2). By following areas of higher protein signal down through the dendrites and axons of a neuron, they determined the speed of vesicle axonal transport (Fig. 2f). Transport of protein vesicles in the axons was fast, averaging ~140 nm/s (Fig. 2c), while dendritic movements were slower and bidirectional, averaging ~4 nm/s (Fig. 2f). This was all performed without the need for any label, minimizing the risk of disrupting the system.Microbes, including bacteria, yeast, and viruses, are significantly smaller than mammalian cells and whole multicellular organisms. MIP, with its submicron resolution, is therefore an ideal tool for single-cell work in these organisms and unlabeled MIP imaging of single microbes is increasing in popularity (50,65,66,68–72).

MIP, paired with Raman, has been used to classify bacteria species in single cells obtained from clinical samples (68). Further work by the Goodacre group showed that MIP had a similar ability to identify bacteria as FTIR, but instead of requiring bulk samples, a single bacterium could be classified (50,68). A clinical advantage is that samples could be identified rapidly without needing to culture for extended periods of time. In a similar vein, Xu et al. probed the response of a single bacterium to erythromycin, a common antibiotic, observing a decreasing protein-to-nucleic acid ratio over time and differentiating between antibiotic susceptible and resistant bacteria (69). In this study, MIP outperformed spontaneous Raman in signal-to-noise ratio (SNR) and sensitivity to metabolic changes.

Several groups have also investigated yeast lipid production without labels using MIP, which is valuable in biomaterials research (70,71). Sun et al. followed the uptake and metabolism of volatile fatty acids into triglycerides in several yeast species, revealing that *Y. lipolytica* performed best at converting butyric and acetic acid to triglycerides, even at very high concentrations (70). They also observed changes in protein bands across the yeast during the incubation with volatile fatty acids, suggesting metabolic upregulation of lipogenic enzymes. Instead of lipid production, Lima et al. observed, at the single-cell level, bacterial generation of the bioplastic poly-3-hydroxybutyrate in Bacillus strains in a label-free manner (73). These works help researchers better understand how bacteria generate useful products and respond to stress, enabling them to select the bacteria best suited for metabolic engineering needs.

## 3.2. Lipid metabolism.

Lipogenesis, the process by which cells generate lipids from glucose or fatty acids, is a critical metabolic pathway central to cellular health (74). Dysregulation is associated with aging and implicated in a wide range of health conditions, including obesity, diabetes, cardiovascular disease, and cancer. Understanding how cells balance DNL, fatty acid uptake from external sources, desaturation reactions, and esterification into storage forms requires techniques capable of distinguishing these parallel pathways with spatial and temporal resolution. MIP microscopy, combined with stable-isotope and bioorthogonal labeling strategies, is well suited to address these questions in both fixed and living cells.

**Isotope labeling in lipogenesis.** $^{13}C$ glucose and MIP allow simple, elegant tracking of DNL: labeled glucose is taken up by the cell and converted via glycolysis and lipogenesis into triglycerides (TAGs), with the isotope label eventually incorporating into the ester carbonyl of the TAGs. Shuster et al. used this method to observe DNL rates in both fixed and live adipocytes with high spatial resolution (75). They observed large cell-to-cell variability in rates of DNL, largely homogeneous rates within individual cells, and good agreement between fixed and living cells. They concluded that live-cell multispectral imaging (acquiring several single-frequency images) can report on DNL rates similarly to fixed hyperspectral images with shorter acquisition times while preserving live-cell morphology.

Dual isotope labeling with deuterated exogenous fatty acids and $^{13}C$-labeled glucose allows concurrent quantification of fatty acid scavenging and *de novo* synthesis by exploiting the vibrational signatures of $C\text{-}^{2}H$ stretching (2214 $cm^{-1}$) and $^{13}C$-shifted ester carbonyls (1703 $cm^{-1}$) (Fig. 3a-c) (21,60,62). Castillo et al. demonstrated that in Huh-7 hepatocytes deuterated oleic acid ($^{2}H$ OA) supplementation increased total lipid content but reduced DNL rates by half, demonstrating suppression of endogenous lipid production when exogenous fatty acids are abundant (Fig. 3d) (60). In contrast, 3T3-L1 adipocytes maintained high DNL rates regardless of OA availability. This illustrates cell-type-specific metabolic programming, where adipocytes constitutively sustain lipogenesis, consistent with their role in energy storage. (Fig. 3e). This difference may be driven by differences in enzyme subtype expression levels between cell types.

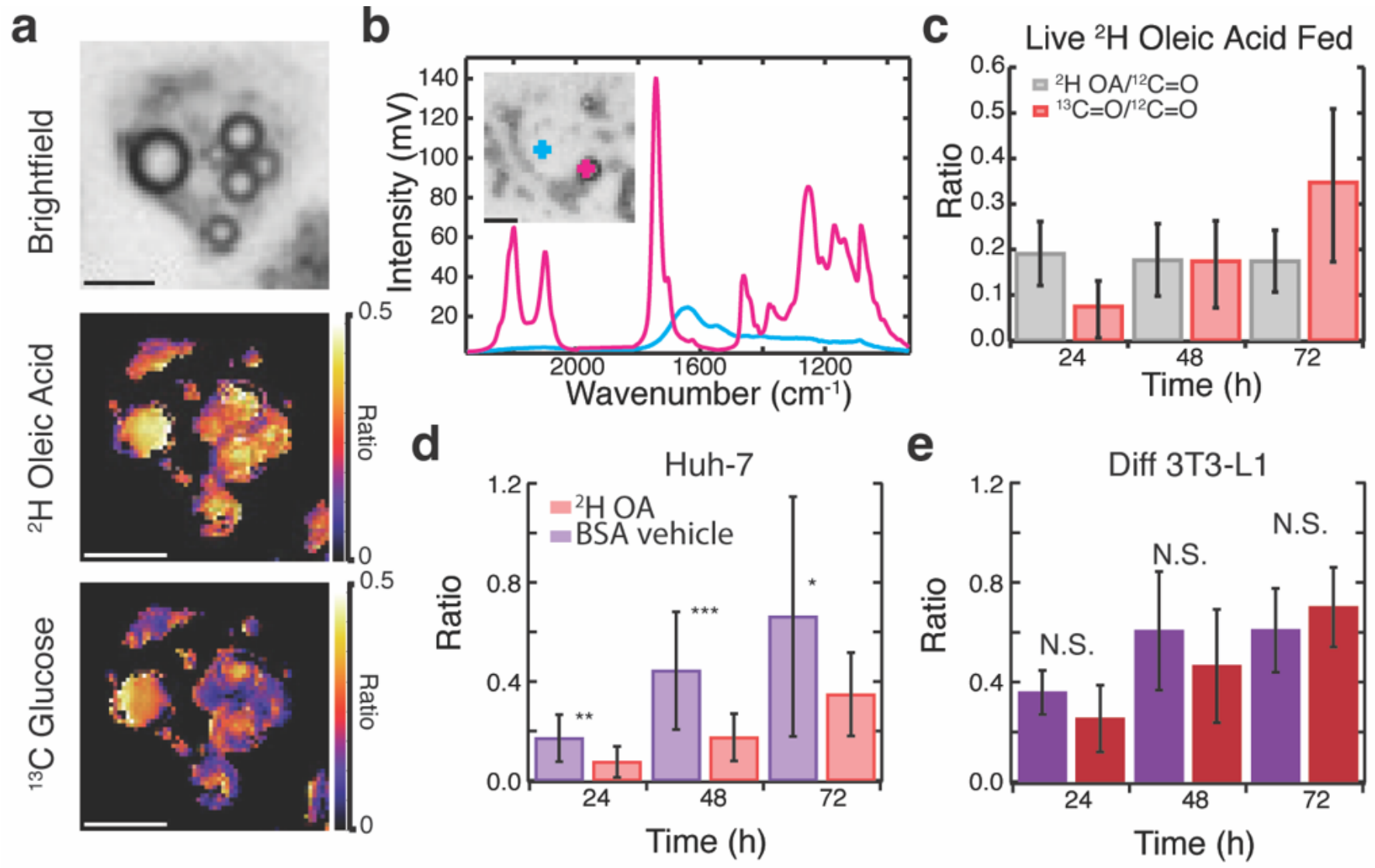

**Fig. 3.** Effects of fatty acid uptake on DNL in hepatocytes (Huh-7) and adipocytes (3T3-L1). (a) A live Huh-7 cell 72 hours after feeding with $^2H$ OA (60 μM) and $^{13}C$ glucose (4.5 mg $mL^{-1}$). (top) Brightfield image, (middle) $^2H$ OA ratio image of $^2H$ lipid to the $^{12}C$ lipid band, after correction, and (bottom) $^{13}C$ glucose ratio images of the $^{13}C$ lipid band to the $^{12}C$ lipid band, after correction. (b) Representative spectra of a live Huh-7 cell (inset) at the 48-hour time point both inside a lipid droplet (pink) and outside a lipid droplet (blue). (c) Average ratios of $^2H$ lipid band (grey) and $^{13}C$ lipid band (red) to $^{12}C$ lipid band across many cells (N = 14). Comparison of ratio of $^{13}C$ lipid to $^{12}C$ lipid in live (d) Huh-7 and (e) 3T3-L1 cells fed both $^2H$ OA and $^{13}C$ glucose (red) or bovine serum albumin (BSA) vehicle and $^{13}C$ glucose (purple) at 24, 48, and 72 h. N = 8–16 cells per time point *p-value < 0.05 **p-value < 0.005 ***p-value < 0.0005 N.S. p-value > 0.05. Scale bars 10 μm. Adapted with permission from reference (60). Copyright © 2024 Royal Society of Chemistry. https://creativecommons.org/licenses/by/3.0/

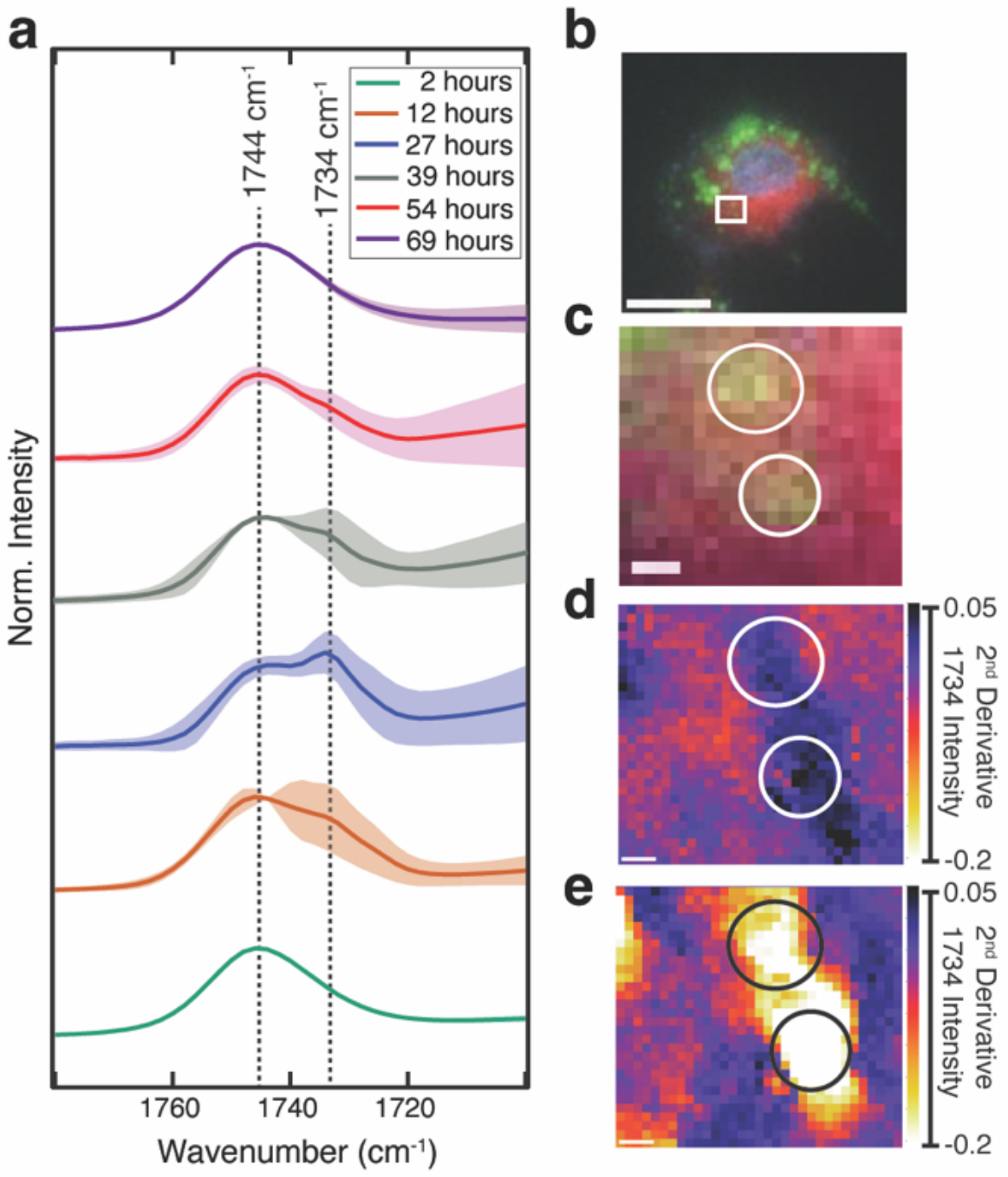

**Fig. 4.** Metabolic intermediates accumulate in the ER near lipid droplets after palmitic acid (PA) feeding. (a) Average normalized MIP spectra across a lipid droplet of a representative Huh-7 cell 2, 12, 27, 42, 54, and 69 hours after feeding $^2H$ PA (60 μM). Shading is one standard deviation of the average normalized spectrum. Vertical dashed lines correspond to the canonical TAG peak at 1744 $cm^{-1}$ and an apparent metabolic intermediate at 1734 $cm^{-1}$. (b) Fluorescent image of a live Huh-7 cell 24 hrs after $^2H$ PA feeding. Green represents LDs, red ER, and blue the nucleus. A white box indicates where hyperspectral imaging was performed. Scale bar is 20 μm. (c) Fluorescence signal in the region where the hyperspectral was collected. LDs are outlined in white. Scale bar is 1 μm. (d) A single wavenumber image depicting the intensity of the second derivative of that hyperspectral at 1734 $cm^{-1}$ showing that the metabolic intermediates are localized to the ER. LDs are outlined in white. Scale bar is 1 μm. (e) An image depicting the intensity of the second derivative of the hyperspectral at 1748 $cm^{-1}$. LDs are outlined in black. Scale bar is 1 μm. Adapted from reference (76). Copyright © 2026 American Association for the Advancement of Science. *https://creativecommons.org/licenses/by/4.0/*

Researchers have further exploited the spatial resolution of MIP to better understand fatty acid metabolism using deuterated saturated fatty acids (62,76). MIP imaging with deuterated palmitic acid ($^2H$ PA) in living Huh-7 hepatocytes revealed an unexpected metabolic intermediate: a time-dependent ester carbonyl stretch at 1734 $cm^{-1}$, distinct from the canonical TAG peak at 1744 $cm^{-1}$ (76). The peak was most apparent approximately 27 hours after palmitic acid dosing (Fig. 4a-b). It was assigned to intermediates accumulating during saturated fatty acid metabolism. Fluorescent staining revealed that the 1734 $cm^{-1}$ signal was concentrated in the endoplasmic reticulum near lipid droplets, appearing in 45% of PA-fed cells but only 12% of OA-fed cells (Fig. 4c-f). This suggests a metabolic chokepoint specific to saturated fatty acids. Analysis of the C-$^2H$ stretching region revealed that palmitic acid enters a rigid lamellar gel phase in the ER membrane, likely slowing lateral diffusion of TAG synthesis enzymes and creating a kinetic bottleneck at the DAG-to-TAG step, a physical, rather than enzymatic, impediment. PA-fed hepatocytes exhibited abnormal, oblong-shaped lipid droplets, correlated with DAG accumulation, possibly arising because DAG's negative intrinsic curvature inhibits the positive membrane curvature required for LD budding, thereby causing ER stress and lipotoxicity.

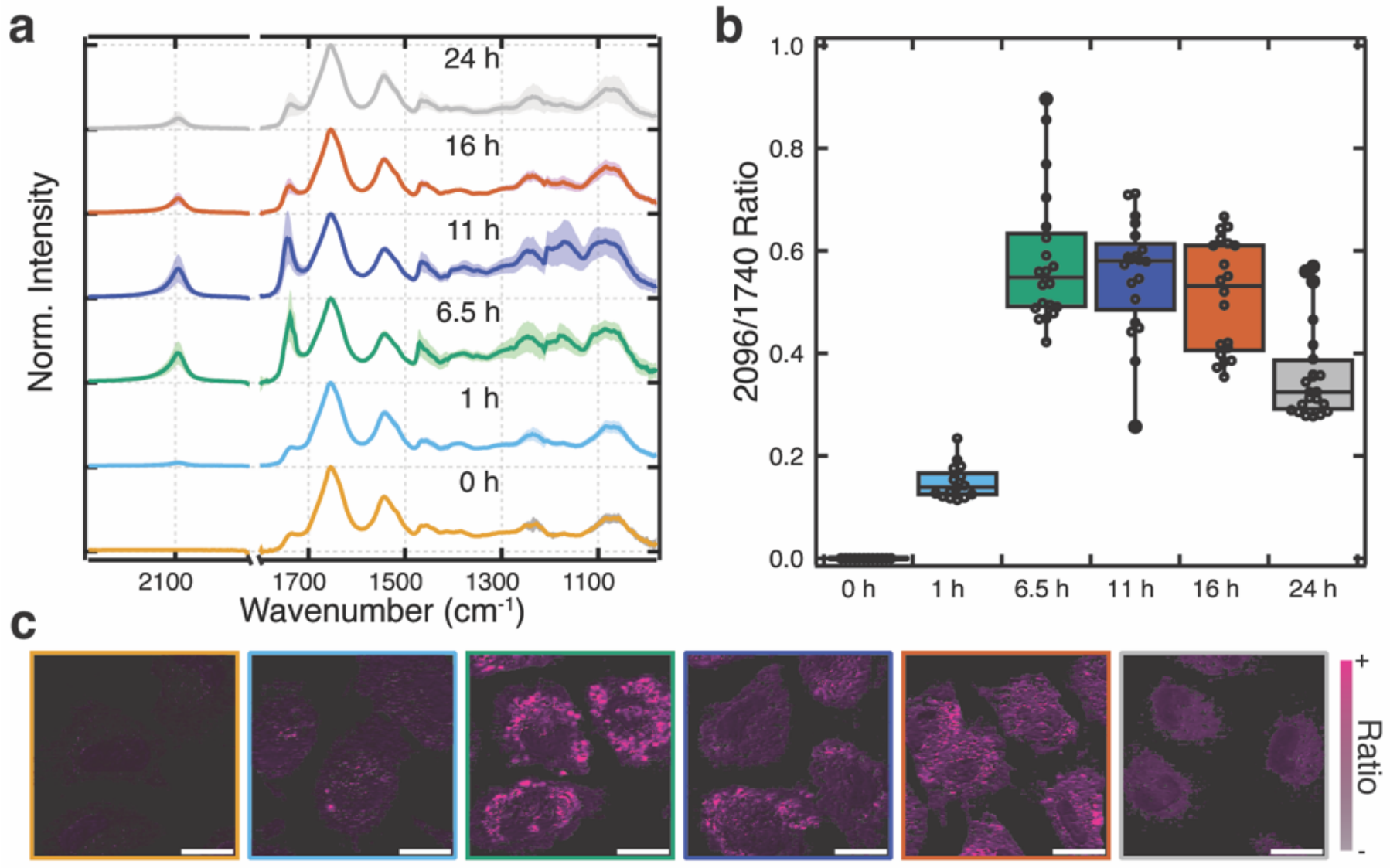

**Fig. 5.** Azido-palmitic acid (PA) labeling in cancer cells. (a) Average MIP spectra of neuroglioma H4 cells incubated with azido-PA (100 μM) collected at 0, 1, 6.5, 11, 16, and 24 hours. Mean and standard deviation are shown in solid curves and shaded areas. Spectra offset for better visualization. (b) Peak ratio of 2096 $cm^{-1}$ (azide) to 1744 $cm^{-1}$ (lipid) calculated from spectral-fitting at each time point. Central horizontal lines in the box plot indicate medians, box limits indicate first and third quartiles, vertical whisker lines indicate minimal and maximum values, the outliers were identified using a coefficient of 1.5 times the interquartile range**.** The number of cells used to plot spectra and peak ratio calculation: 0 h (n = 12), 1 h (n = 15), 6.5 h (n = 20), 11 h (n = 20), 16 h (n = 20), 24 h (n = 22). (b) Representative MIP ratio images of 2096 $cm^{-1}$ (azide) to 1744 $cm^{-1}$ (lipid) showing synthesis of new labeled lipids at each time point. Scale bars are 20 μm. Adapted from reference (77). Copyright © 2024 Springer Nature. *https://creativecommons.org/licenses/by/4.0/*

**Azide and alkyne labeling.** Azide and alkyne moieties have also been used to track lipid metabolism using MIP. The large cross-section of the azide, many times that of C-$^2H$ stretches, makes it a particularly attractive tag (21,77). Bai et al. used azido-PA as a probe of lipid metabolism rates across life forms, from cancer cells to organoids to whole organisms (77). They observed a sharp peak at 2100 $cm^{-1}$ in cancer cells fed azido-PA. The peak increases for 6.5 hours, then stabilizes, and then decreases after 16 hours (Fig. 5a-b). Imaging revealed that this peak localized to lipid droplets (Fig. 5c). Importantly, however, Castillo and Davis demonstrated that the triple bond can disrupt lipid packing; therefore, the tag should be employed cautiously (76). Paiva and Schmidtt cleverly increased sensitivity by implementing a heterodyne MIP approach. They directly observed alkyne-labeled PA despite the alkyne moieties’ low cross-section in the IR. Notably, alkyne-labeled PA can serve as both an MIP and a Raman probe (78).

### 3.3. Protein Metabolism.

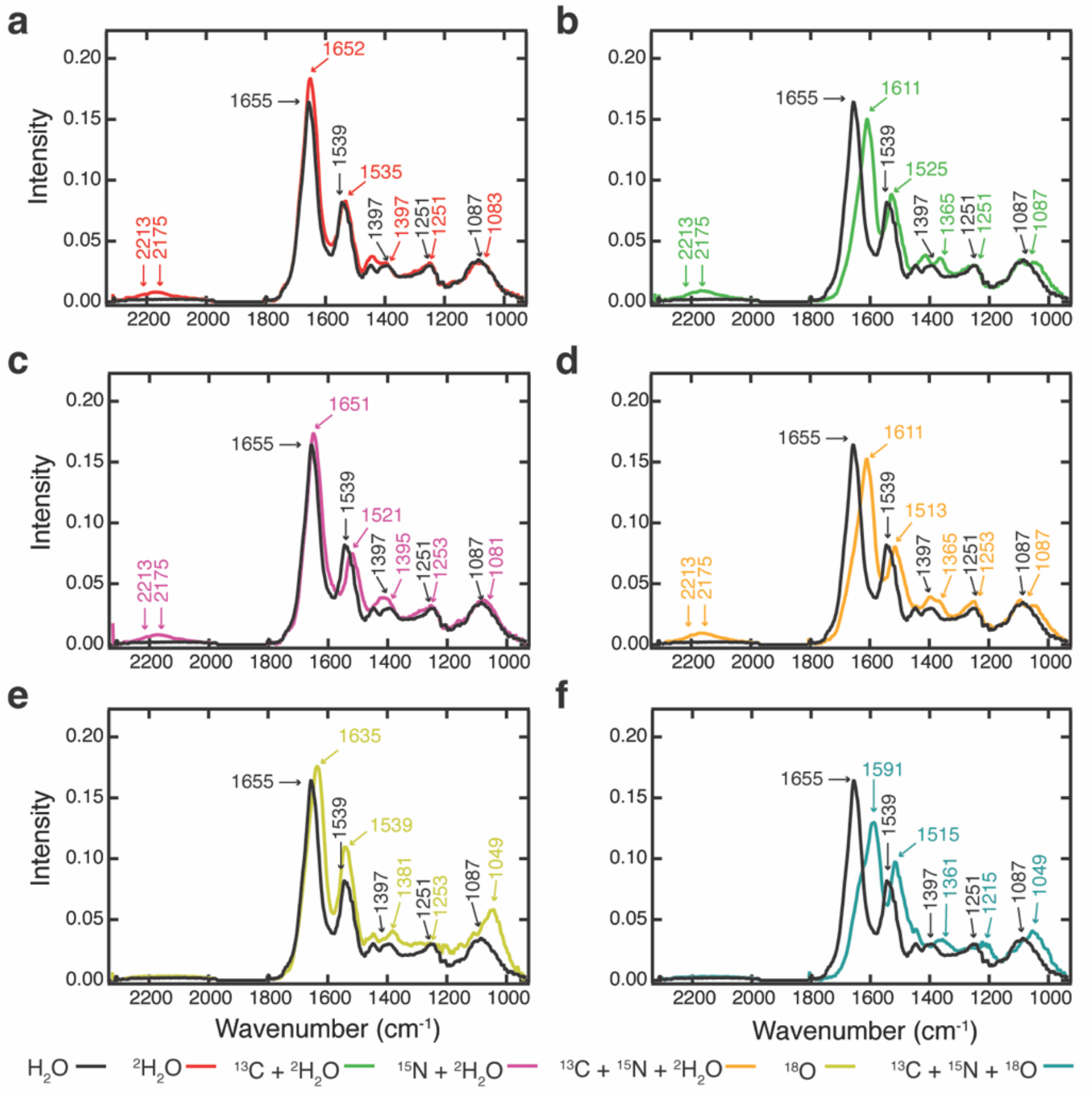

**Fig. 6.** Isotope labeling in dried bacteria. The average MIP spectra (n = 55 cells) of *E. coli* single cells cultured in minimal medium with diverse combinations of heavy isotopes, both individually and in combination. The spectra cover (a) $H_2O$ and $^2H_2O$, (b) $H_2O$ and $^{13}C + {}^2H_2O$, (c) $H_2O$ and $^{15}N + {}^2H_2O$, (d) $H_2O$ and $^{13}C + {}^{15}N + {}^2H_2O$, (e) $H_2O$ and $^{18}O$, and (f) $H_2O$ and $^{13}C + {}^{15}N + {}^{18}O$. Adapted from reference (34). Copyright © 2025 Elsevier. *https://creativecommons.org/licenses/by/4.0/*

Proteins perform diverse functions throughout the cell, and controlled protein production is critical for all metabolic pathways, as enzymes catalyze metabolic reactions. Proteins can also dynamically reorganize into aggregates, phase-separated condensates, and organelles (1,79). MIP with vibrational probes has been used to monitor global rates of protein synthesis as a marker of cellular function and to track specific proteins in the cell.

**Isotope labeling for tracking global protein synthesis.** Rates of global protein synthesis in bacteria are useful for determining general cellular health. Isotopically labeled glucose, or other primary carbon source, is metabolized into proteins, lipids, carbohydrates, and nucleic acids (Fig. 1). IR signal from labeled proteins, however, most notably the amide-I and amide-II, is the most easily resolved band in bacteria.

Many researchers have successfully collected MIP spectra from stable isotope labeled bacteria (34,80–82). Shams et al. have fully characterized how $^{13}C$ and $^2H$ labeling via isotopically labeled glucose affects vibrational bands in *E. coli* (Fig. 6) (34). They have further characterized shifts coming from growth in $^2H_2O$ or $H_2{}^{18}O$, and with $^{15}N$ as the only nitrogen source in various combinations (Fig. 6). $C\text{-}^{2}H$ stretches in proteins, carbohydrates, and lipids from growth in $D_2O$ show in the cell silent region, but have low intensity as compared to the amide-I (Fig. 6a-c,e). $^{13}C$ glucose however, produces large (>40 $cm^{-1}$) shifts in the amide-I, which are moderately increased by additional $^{18}O$ labeling and not affected by concomitant $^{15}N$ labeling (Fig. 6b,c,f). Isotopic incorporation is visible after 30 minutes of growth in all cases.

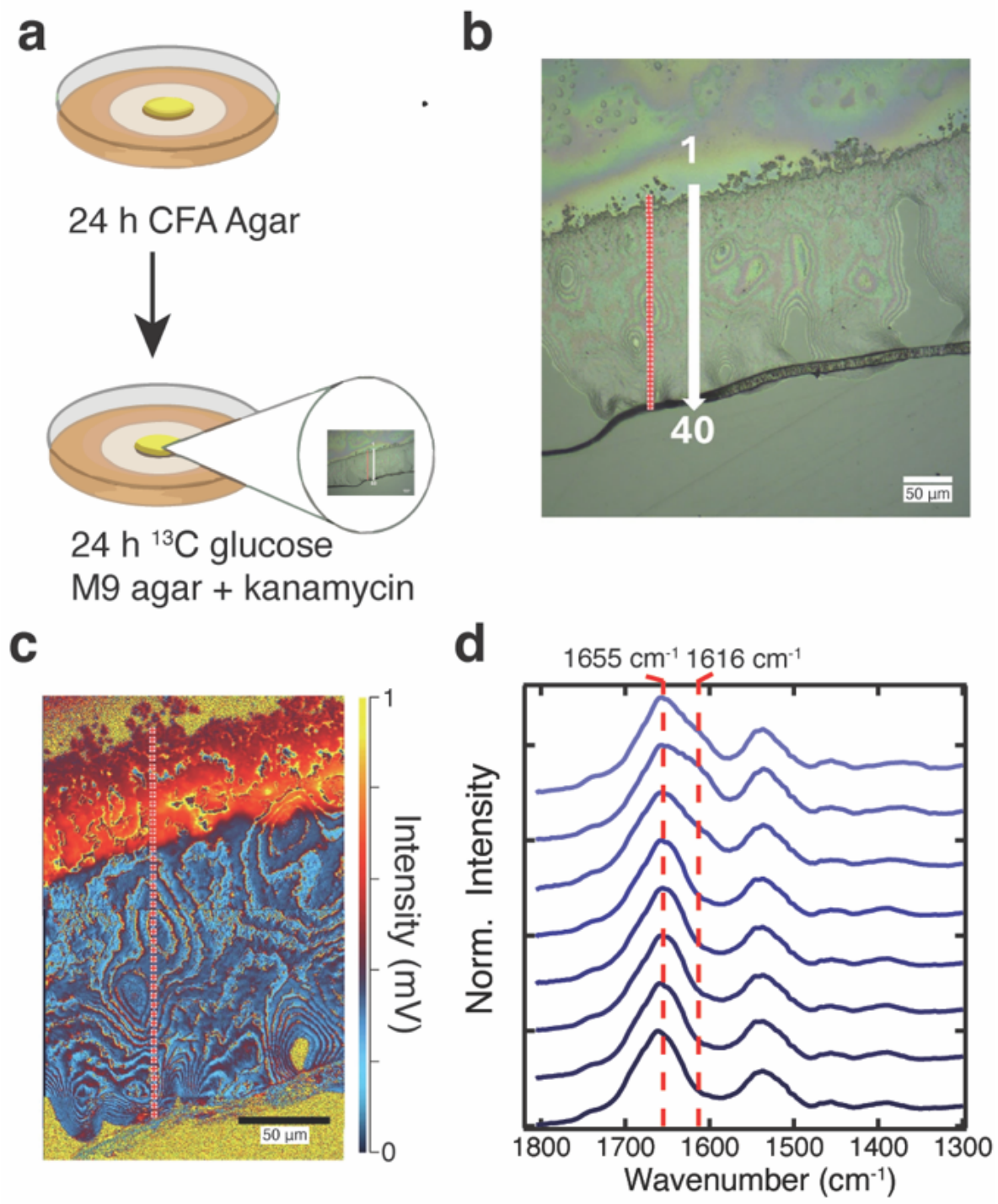

**Fig. 7.** Effects of kanamycin on protein metabolism through biofilm depth. (a) Diagram describing biofilm growth conditions and demonstrating where in the biofilm the section has been obtained, in this case a central region of the biofilm. (b) Optical image of biofilm section grown with kanamycin with red markers highlighting point spectra that were collected every 5 µm, and numbers indicating the collection order. (c) MIP image of ratio of 1616 $cm^{-1}$ ($^{13}C$ amide-I) to 1655 $cm^{-1}$ ($^{12}C$ amide-I) indicating where $^{13}C$ from the growth medium is incorporated into proteins. The image indicates a changed carbon incorporation pattern compared to the untreated sample, with no visible carbon incorporation at the bottom of the biofilm, and reduced incorporation at the top of the biofilm compared to untreated. (d) Point spectra collected through the depth of the biofilm arranged, top to bottom, in order of collection. Each normalized plotted spectrum comprises of five averaged point spectra, which are shown on the biofilm image as red markers (b and c sections). Spectra are offset for clarity. These spectra demonstrate the shifts in amide-I throughout the depth of the biofilm and confirm that the effect seen in the ratioed image is reflected in the full spectra. Adapted from reference (83). Copyright © 2026 Springer Nature. *https://creativecommons.org/licenses/by/4.0/*

The rapid metabolism of isotopically labeled glucose was exploited by Guo et al. to detect the susceptibility of *E. coli* to antibiotics (84). Bacterial samples diluted to match concentrations found in clinical samples were treated with antibiotic and $^{13}C$ glucose. Resistant bacteria incorporated the isotope label and had high ratios of $^{13}C$ amide-I/$^{12}C$ amide-I while susceptible bacteria had low ratios as metabolism shut down. As this was imaged at a single cell level, even low amounts of antibiotic resistance could be detected within three hours of treatment. Smaje et al. furthered this technique by applying $^{13}C$ glucose to antibiotic-resistant *Salmonella* biofilms with and without antibiotics to investigate how metabolic activity shifted throughout the biofilm in response to bacteria (83). They found that metabolism varied throughout the biofilm thickness, with the highest rates of protein synthesis at the edges of the biofilm and the lowest in the core. Antibiotic treatment with an antibiotic to which the bacteria had resistance did not alter metabolism. Treatment with an effective antibiotic halted protein synthesis at the bottom of the film and slowed it at the surface of the biofilm as evidenced by an unchanging ratio of $^{13}C$ amide-I to $^{12}C$ amide-I after treatment with $^{13}C$ glucose and antibiotic (Fig. 7).

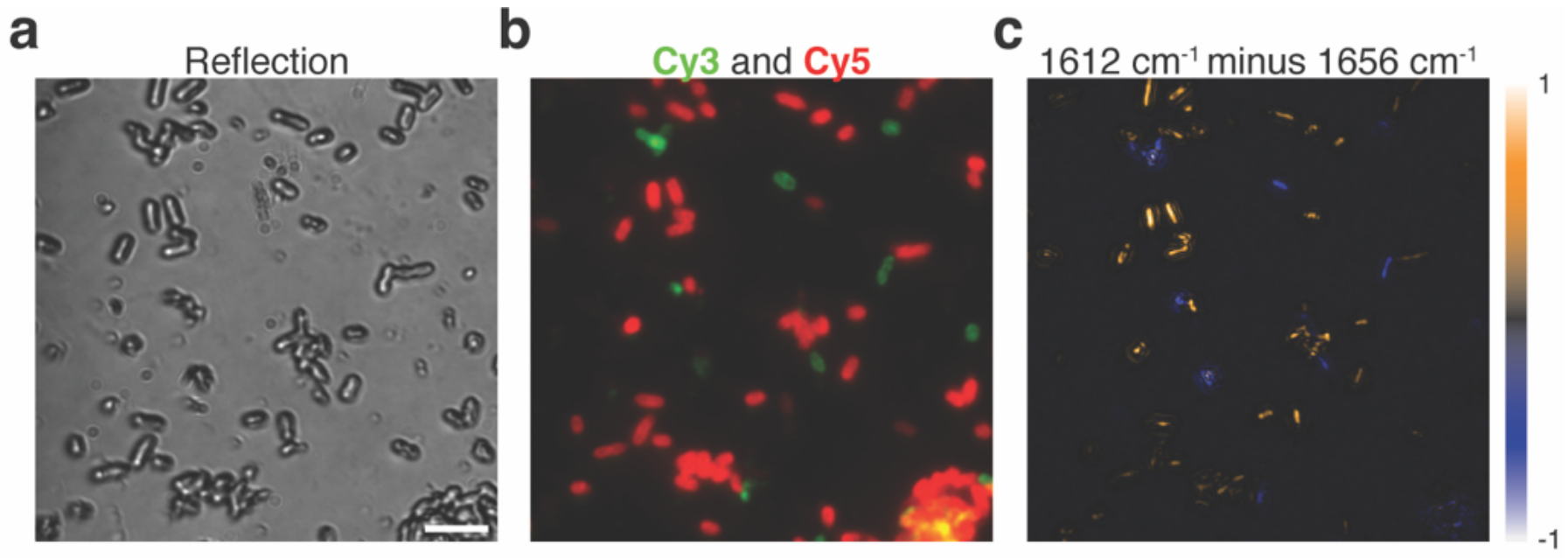

**Fig. 8.** MIP-FISH in isotope-labeled bacteria mixtures. *E. coli* cells were incubated with 0.4% (w/v) $^{13}C$-glucose and hybridized with a Gam42a–Cy5 oligonucleotide probe, while *B. theta* cells grown in the presence of $^{12}C$-glucose were hybridized with a Bac303–Cy3 oligonucleotide probe. (a) Reflection image shows the cell morphology of the bacterial mixture. Scale bar is 5 μm. (b) Fluorescence imaging for identification of *E. coli* (red) and *B. theta* (green). (c) Subtraction of two MIP images (intensity at 1612 $cm^{-1}$ minus intensity at 1656 $cm^{-1}$) showing that a portion of the cells have incorporated $^{13}C$ into the protein (in yellow), while other cells showed no $^{13}C$ labeling (in blue). (C) Adapted from reference (85). Copyright 2023 © American Chemical Society. *https://creativecommons.org/licenses/by/4.0/*

Although MIP alone can differentiate bacterial species (section 3.1), this generally requires significant data processing. Bai et al. combined $^{13}C$ labeling of bacteria with MIP and fluorescence in situ hybridization (FISH) to track protein synthesis rates and identify the bacteria species in mixed samples (Fig. 8) (85). FISH uses fluorescently labeled oligonucleotide probes that hybridize only with target DNA. In this study, a green Cy3 probe targeting DNA specific to *B. theta* cells and a red Cy5 probe targeting DNA specific to *E. coli* were added to a mixed sample mimicking a human microbiome. $^{13}C$ glucose was also added to the media. The cells fluoresced according to their identity and the difference between $^{13}C$ amide-I (1612 $cm^{-1}$) intensity and $^{12}C$ amide-I (1656 $cm^{-1}$) intensity revealed the differing rates of protein synthesis between the two species. This could be used in the clinic to identify the bacteria species present, which bacteria species are antibiotic resistant, and which species are replicating at a rapid rate.

**Azide probes for probing global protein synthesis.** Fewer MIP studies have used bioorthogonal labels to follow global protein synthesis. This may be because isotope labeling is less perturbative than bioorthogonal labeling, or because isotope labeling has been sufficient for applications so far. However, azidohomoalanine (AHA) has been used extensively to identify newly synthesized proteins by FTIR, Raman, and mass spectrometry, as the azide peak is far removed from other cellular signals and its large cross-section enables easy detection even at low levels of incorporation (39,86–88). AHA is an effective MIP probe in both mammalian and bacterial systems, including at the single cell level, as demonstrated by Shuster et al. (Fig. 9) (63).

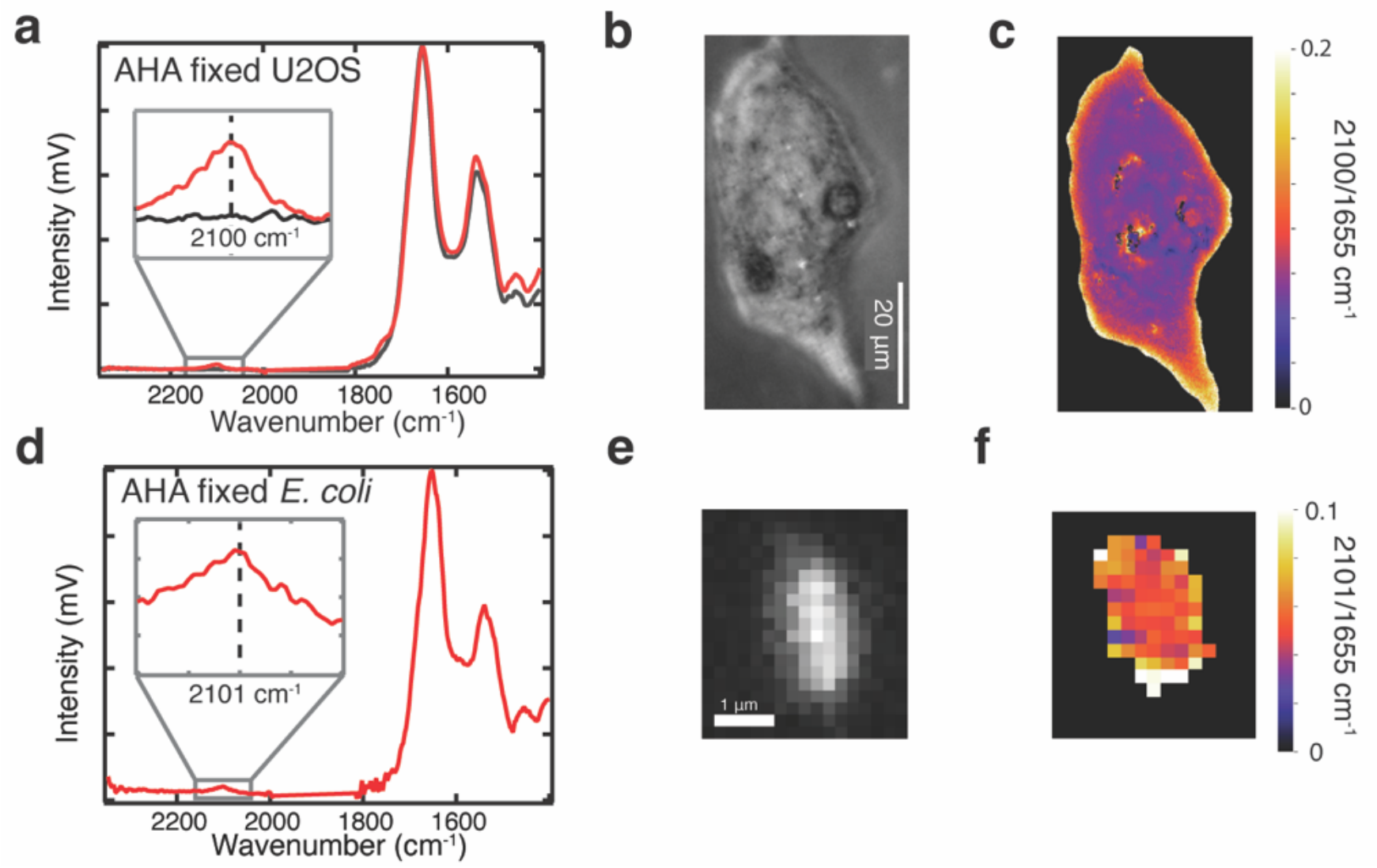

**Fig. 9.** AHA labeling for probing global protein synthesis in fixed cancer cells and *E. coli*. (a) MIP spectrum in a fixed U2OS cell with (red) and without (black) AHA feeding (24 hrs, 5 mM). Inset: Azide region. (b) Brightfield and (c) MIP ratio image (2100/1655 $cm^{-1}$) of fixed U2OS cell incubated with AHA (24 hrs, 5 mM). (d) MIP spectrum of a single fixed *E. coli* cell expressing GFP with AHA feeding (16 hrs, 40 mg/L) Inset: Azide region. (e) Fluorescent image, and (f) ratio image of single *E. coli* cell expressing AHA labeled GFP. Adapted with permission from reference (63). Copyright © 2025 American Chemical Society.

**Protein-specific bioorthogonal probes.** Azide and nitrile moieties can be paired with MIP to follow specific proteins, either through direct labeling or labeling of a protein substrate. Azide moieties have been used to label the side chains of specific amino acids in single proteins and follow their expression using MIP. Shuster et al. demonstrated the successful incorporation and detection of *p*-azidomethyl-phenylalanine into sfGFP at a single site in *E. coli* (63). *p*-Azidophenylalanine, a more common IR probe with a larger cross-section, however, was undetectable. This was attributed to the photoreactive nature of the amino acid; the visible laser in the MIP destroyed the azide moiety. This highlights the importance of carefully selecting compatible metabolic probes.

Figure redacted in the preprint due to third-party copyright restrictions . Please see reference 89 Figure 5 (https://doi.org/10.1038/s41592-023-02137-x) or the final publication of this preprint.

**Fig. 10.** Nitrile chameleons probe enzyme activity in *C. elegans* and brain tissue. (a) Simultaneous activity mapping of phosphatase and caspase in UV-pretreated *C. elegans* incubated with the nitrile chameleons (50 μm) for 1 h. (b) Colocalization analysis of the mapping in (a) Pearson’s $r = 0.23$, indicating low spatial correlation. (c) Simultaneous mapping of phosphatase and caspase activities in doxorubicin (Dox) pretreated (1 μM) mouse cerebral cortex sections after 4 h incubation with the nitrile chameleons (50 μm) (Pearson’s $r = 0.34$).

He et al. used nitrile-labeled enzyme substrates, called nitrile chameleons, to probe metabolic enzyme activity in living cells and organisms (89). These probes are detectable in this MIP configuration at sub-micromolar concentrations. Because nitrile groups have narrow absorption bands that are sensitive to the local environment via Stark effects, the nitrile band shifts by ~20 $cm^{-1}$ upon substrate cleavage (90). The researchers further modified the substrate with a self-assembly moiety that, upon cleavage, immobilized the substrate via fibrillization, preventing diffusion and increasing signal. Thus, the probe reveals not only substrate/enzyme location but also enzyme activity. To follow this dynamic process, a high-speed laser scanning version of MIP was constructed. Labeled substrates were designed for both caspase and phosphate enzymes, and He et al. measured the activity of these enzymes in cancer cells, *C. elegans*, and living brain tissue (Fig. 10). The nitrile absorption bands of the caspase and phosphatase substrates do not overlap. This allows for multiplexed imaging of both enzymes’ activities concomitantly (Fig. 10). Phosphatase activity was tracked by endocytosing the substrate and its subsequent non-diffusive transport across the cell and detected by the appearance of the cleaved-substrate absorbance band at 2174 $cm^{-1}$. Caspase activity was also visualized by using the caspase nitrile chameleon probe with a band at 2225 $cm^{-1}$. The cleaved substrates of both enzymes showed weak colocalization in apoptotic cancer cells (induced via doxorubicin), suggesting possible caspase-mediated cleavage of phosphatases (Fig. 10b-c). Beyond the biological implications, this work also highlighted how bioorthogonal probes can be used for many “color” imaging as the probe bandwidths are narrow and, therefore, using more IR “colors” is likely possible in the future.

### 3.4. Carbohydrate metabolism.

MIP tracking of metabolic pathways outside of lipid and protein synthesis has been more limited, but similar labeling techniques can be applied. For example, isotopically labeled glucose is metabolized into more complex carbohydrates in the cell, which may be visualized in shifts in the fingerprint region of the spectra. However, crowding in the fingerprint region and relatively low concentration of carbohydrates in the cell can complicate isotope labeling. Therefore, bioorthogonal labels like azide may be preferable for carbohydrate studies (91). As covered in Chapter 4.6, Xia et al. visualized azide-labeled carbohydrate incorporation into glycans on the extracellular membrane of bacteria, yeast, and mammalian cells using MIP (92). The researchers demonstrated the metabolism of several azide labeled carbohydrates and revealed that, when used for click chemistry, not all azide molecules react, leaving some metabolites invisible. This implies that MIP may be a superior technique as compared to click enabled fluorescence when visualizing all metabolites is critical.

### 3.5. Nucleic acid metabolism.

MIP has not yet been used to study nucleic acid metabolism. However, several nucleic acid vibrational probes are available and are likely compatible with MIP. These include 5-ethynyl-2′-deoxyuridine (24), 3-picolyl azide adenine dinucleotide (23), and 3′-end 2′-*O*-(2-azidoethyl) derivatized RNA (93). In the future, these probes may be used to assess bacterial susceptibility to antibiotics that target nucleic acid production, such as ciprofloxacin, to monitor oxidative damage in bacterial cells, or to measure rates of DNA and RNA production across the cell cycle (94).

## 4. Outlook.

MIP has been used to track metabolism across bacteria, mammalian cells, tissues, organoids, and whole organisms. As new forms of MIP are developed that can image lower concentrations with higher spatial resolutions at faster speeds, even more dynamic imaging will become possible. Looking forward, there are several areas in which we expect MIP to contribute to understanding metabolism. We anticipate more site-specific tracking of proteins and enzymes involved in metabolism using the tools developed in Xia et al (92). We predict that MIP will allow even more insight into the role of fatty acids in cellular health and disease, as unsaturations are colocalized with cellular compartments (76,95). MIP will continue to be combined with other tools, such as Raman and FISH, to better track metabolic changes and identify biomolecules and organisms (66,69,81,85). Finally, we predict that drug metabolism will be a new area of interest for MIP, as many drugs have distinct vibrational profiles (63). This enables tracking of drug uptake and breakdown, as well as localization within cellular compartments, without the need for any labels (96). Isotope or bioorthogonal labels could also increase spectral clarity.

In summation, MIP with vibrational probes has already helped reveal how saturated fatty acids block enzyme activity to damage lipogenesis and cell health (76), and showcased interactions between phosphatase and caspase enzymes in apoptosis (89), amongst other accomplishments. As resolution, sensitivity, and speed increase, MIP will become an invaluable tool in following metabolism across the living cell and understanding how it adapts to stress and disease. When selecting vibrational probes for metabolic imaging, each has its own utility. $^{13}C$ probes can follow carbon flux and retain protein structural information but suffer from some overlap with native proteins (34). $^{2}H$ avoids overlap but lacks structural information and has a comparatively low cross-section (34). Azide moieties have powerful SNR and allow for site-specific labeling, but can be disruptive (63,76,92). The multiplexing of these probes, however, combined with powerful MIP techniques, allows for the investigation of nearly any metabolic pathway, from specific enzymes to all of lipogenesis (60,89).

## 5. Acknowledgements.

This work was supported by a Beckman Young Investigator Award from the Arnold and Mabel Beckman Foundation (https://dx.doi.org/10.13039/100000997). S.O.S was partially supported by the NIH under training grant T32 GM008283 and by a National Science Foundation Graduate Research Fellowship under grant DGE-2139841.

## 6. References.